\documentclass[runningheads]{llncs}
\usepackage[T1]{fontenc}
\usepackage{newtxtext}
\usepackage[varvw]{newtxmath}
\usepackage{amsmath,booktabs,array,tikz}
\usepackage{graphicx}
\usepackage[hidelinks,pdfusetitle,pdflang={en}]{hyperref}
\usetikzlibrary{arrows.meta}
\usepackage{pgfplots}
\pgfplotsset{compat=1.18}
\definecolor{routeLocal}{HTML}{295985}
\definecolor{routePublic}{HTML}{00766E}
\definecolor{routeSecure}{HTML}{AD4C20}
\newcommand{\Private}{\ensuremath{\mathsf{Private}}}
\newcommand{\Public}{\ensuremath{\mathsf{Public}}}
\newcommand{\Approved}{\ensuremath{\mathsf{Approved}}}
\newcommand{\Local}{\ensuremath{\mathsf{Local}}}
\newcommand{\MPC}{\ensuremath{\mathsf{MPC}}}
\newcommand{\PtwoP}{\ensuremath{\mathsf{P2P}}}
\title{PrefixLift: Authorized Prompt Reordering for Selective Two-Party LLM Inference}
\titlerunning{PrefixLift: Authorized Prompt Reordering}
\author{Yu~Sun\inst{1}\thanks{Corresponding author.} \and
Zuodong~Xiang\inst{2} \and
Yike~Zhang\inst{3} \and
Simon~Zhang\inst{4} \and
Jack~Liu\inst{5} \and
Haolan~Zheng\inst{6} \and
Xinyu~Guan\inst{5} \and
Yingfan~Xu\inst{7} \and
Pengcheng~Xu\inst{8}}
\authorrunning{Y. Sun et al.}
\institute{University of Pennsylvania, United States\\
\email{yu.sun@alumni.upenn.edu} \and
University of California, Davis, United States \and
Johns Hopkins University, United States \and
California State University, Long Beach, United States \and
Independent Researcher, United States \and
University of Florida, United States \and
Oklahoma State University, United States \and
University of California, Irvine, United States}
\begin{document}
\maketitle
\begin{abstract}
Moving an authorized public instruction before a private field can
reduce the cost of causal attention under two-party computation (2PC).
We test this effect with two prompt layouts, a trusted client acting as
dealer, and semi-honest workers. The workers compute one attention
head's QK scores and the output projection. The client executes the
remaining model operations. Across 1,440 protected Pythia-70M and
Pythia-160M executions, moving the public note keeps mean peer openings
at 25,600 bytes across three lengths, while total traffic still grows.
Trusted-local FP32 has lower median latency on TCP loopback. On 160M,
reordering drops field-copy accuracy from 113/144 to 77/144 and raises
accuracy from 549/872 to 649/872 for one fixed prompt pair on the SST-2
development split. The 70M and plaintext Qwen3-0.6B results expose a
shift toward negative predictions. For a finite domain of four candidate
values per schema, exhaustive FP32 checks admit 12 of 36 layout changes
on 160M. Subsequent protected runs preserve all 288 in-domain baseline
decisions across both Pythia checkpoints. These results characterize
a communication benefit and a separate prediction risk for authorized
prompt reordering.
\end{abstract}

\section{Introduction}
P2P serving pools heterogeneous compute~\cite{petals,planetserve}.
Peers in plaintext deployments can see prompts or activations they process.
Privacy-aware routing, encrypted retrieval and plan caching address
placement and reuse~\cite{ppmi,prism,apc}. On-device RAG offers a separate
perspective on latency, memory and energy trade-offs when inference
stays local~\cite{cheng-device-rag}. Cryptographic inference incurs
communication and latency costs~\cite{bolt,puma}.

Our question is whether moving already authorized text ahead of a
private field reduces the work of a fixed 2PC backend, and whether the
resulting prompt still gives the same prediction. We derive the QK
cost from the causal dependency boundary and cross two layouts with two
operator policies. We compare the resulting routes against a manual
serialization and trusted-local baselines. Experiments cover a
synthetic field-copy task and SST-2 classification. Only the synthetic
task has a candidate domain small enough for exhaustive layout checks.

\section{Threat Model and Execution Semantics}
\paragraph{Participants and disclosure.}
A trusted client owns user context $X_u$ and authorizes specific disclosures.
Public P2P peers can inspect their plaintext and behave adversarially.
We assume confidential, authenticated channels for any deployed share
traffic. Model weights are public. The threat model permits leakage of
timing, task shape, request length and peer identities.

\paragraph{Privacy types and execution paths.}
A task node or operator edge is typed by schema and sensitivity $\ell\in\{\Public,\Approved,\Private\}$. The $\Approved$ label is allowed only for a named, user-authorized egress field; it is \emph{not} inferred by the optimizer. Join propagation makes any result private when it depends on undisclosed private values. A node executes (1) \Local{} on the trusted device, (2) public $\PtwoP$ in plaintext only on $\Public$ or explicitly $\Approved$ values, or (3) $\MPC$ on secret shares. Private values in a share-based path are never reconstructed on public peers. A public key identifying a cached artifact must be derived exclusively from approved/public properties; a key constructed from private bindings would be a secret-dependent side channel.

\paragraph{Cryptographic stages.}
S0 denotes trusted local execution, S1 semi-honest 2PC, S2 semi-honest
honest-majority 3PC, and S3 active security. Each stage fixes a backend
and corruption model before costs can be compared. Our S1 prototype uses
a trusted client as dealer and assumes at most one statically corrupted
worker in each fixed pair, with no adversary observing both parties' shares.
The experiment uses unauthenticated TCP loopback on one trusted host.
The two pairs are process roles on that host. Their separation in the
figure does not establish independence against host compromise.

\section{Authorized Layout Selection}
A schema identifies the private field, the note that may be disclosed,
and whether record order matters. On the typed records, the serializer
can move the public note ahead of the private field only when the
record is order-insensitive. For each allowed binding, it checks that
the two layouts preserve the record and token inventory and that the
public prefix is invariant to the binding within each layout. At
execution time the trusted caller authorizes disclosure of the
resulting prefix activations.

\begin{figure}[t]
\centering
\input{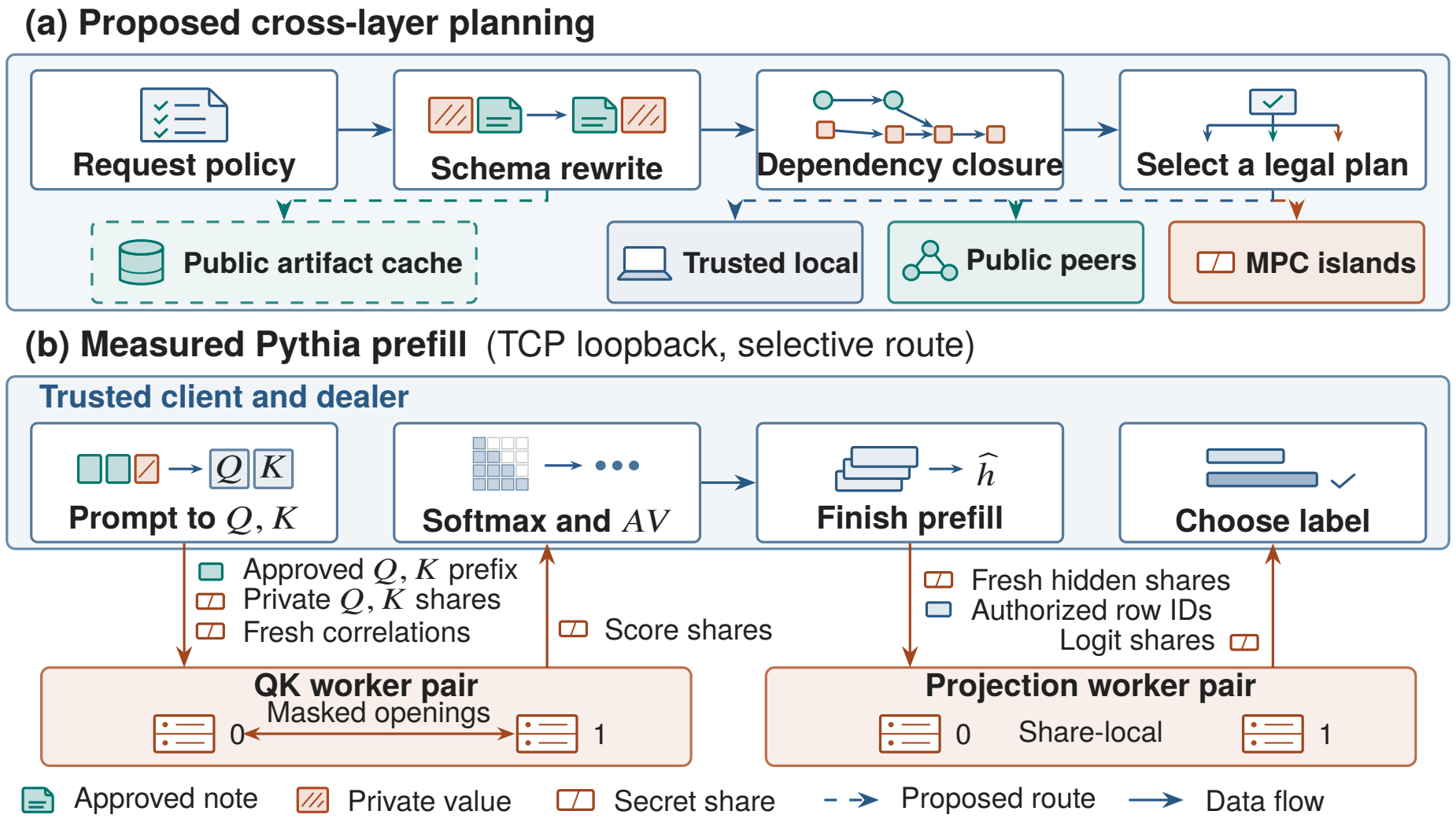}
\Description{Panel a uses a checklist, a token swap and a dependency graph to show the proposed planner. Panel b uses a triangular score grid, a stack of local layers and candidate score bars to show measured prefill. The trusted client sends approved Q and K vectors, private shares and fresh correlations to one worker pair, which returns score shares. The client then finishes prefill locally, sends fresh hidden-state shares to a separate projection pair and reconstructs its returned logits.}
\caption{(a) Proposed planning. (b) Measured selective prefill. The client
recovers one head's QK scores and shares the final state for projection.
Both worker pairs ran as separate processes on the client's host. Adapted from a Gemini Nano Banana rendering.}
\label{fig:arch}
\end{figure}

\paragraph{From task rewrite to operator placement.}
Figure~\ref{fig:arch}(a) links schema-level prompt rewriting to
operator-level dependency tracking. PrefixLift applies this interface
to two layouts. The serializer derives each candidate's eligible causal
prefix from its tokenized layout and first private position. The planner
uses that boundary to estimate QK cost: a public note after the private field may have hidden
states that depend on that field. Given authorization to disclose the
prefix activations, the boundary determines which causal QK products
are clear, linear on shares, or require private multiplication. With
the 2PC backend and input shape fixed, the planner selects the legal
layout with fewer private multiplications. Panel~(b) shows the measured
route. The cache and remote routing in panel~(a) are extensions to
the measured prototype.

\paragraph{Causal-attention dependence.}
For a \emph{dense causal} decoder with fixed public length, positional
indices, attention mask and other auxiliary inputs, let $s_i=1$ when
position $i$ contains an undisclosed private input. A conservative
privacy-closure label for a hidden state at position $t$ is
\begin{equation}\label{eq:prefix}
  q_t=\bigvee_{i\leq t}s_i,\qquad
  F_{\rm safe}=\frac{1}{L}\sum_{t=1}^{L}(1-q_t).
\end{equation}
Under dense causality, even approved suffix states can depend on earlier
secrets. Sparse masks or justified declassification can change closure.
Closure is computed after rewriting because the rewrite changes $s_i$.
With $k$ uniformly placed private positions in $L$ tokens, the
$k+1$ public gaps are exchangeable and sum to $L-k$. The expected prefix
is $(L-k)/(k+1)$, giving an expected $F_{\rm safe}$ of $15\%$ at $L=16,k=4$.

\section{Security Boundary}
The prototype separates three conditions for authorized execution:
\begin{enumerate}
\item \textbf{Plaintext inputs.} The trusted caller authorizes Q/K
activations before the first private-dependent position. The kernel
checks the supplied prefix bounds and relies on the caller for authorization.
\item \textbf{Private products.} A public--private product is linear
on the private operand's shares. Private--private products use fresh
dealer-supplied Beaver correlations. Workers exchange masked
differences and retain output shares.
\item \textbf{Release.} The trusted client reconstructs scores and
logits locally and creates fresh shares for the next operator.
Projection workers receive candidate row IDs only when the caller
authorizes them.
\end{enumerate}

Workers can observe dimensions, the prefix boundary, routing and timing.
The confidentiality argument assumes the trusted dealer and the stated
semi-honest corruption model across both worker pairs, with authenticated
confidential channels in a deployment~\cite{canetti}. The loopback
experiments measure functionality and costs on one host.

\section{Diagnosing Causal Dependence}\label{sec:cpu}
\paragraph{Question and implementation.}
We perturb only secret-position vectors in a random frozen two-layer
causal Transformer ($d=32$, four heads, FFN width 64, length 16). We test
0/25/50/75/100\% private fractions and prefix, suffix and uniformly
sampled interleaved placements. Four seeds and 12 perturbations per cell
give 720 pairs and 16 state comparisons per pair. PyTorch 2.10 CPU and
PyTorch 2.8 Apple Silicon reproduce the same counts.

\paragraph{Results.}
Across 11,520 comparisons, states labeled public by Eq.~\eqref{eq:prefix}
stay within $10^{-6}$ drift and every private-dependent state changes.
A position-only rule misses 2,133 changed outputs. At 25\% private
tokens, a suffix leaves 75\% of states public, a prefix leaves none
and random placement leaves 15.0\% public on average.

\begin{figure}[tb]
\centering
\begin{tikzpicture}
\begin{axis}[width=11.5cm,height=5.0cm,
  xmin=-4,xmax=104,ymin=-4,ymax=104,
  xtick={0,25,50,75,100},ytick={0,25,50,75,100},
  xlabel={Private input tokens (\%)}, ylabel={Public output states (\%)},
  legend style={font=\footnotesize,at={(.5,1.04)},anchor=south,legend columns=2,
                draw=none,fill=none,cells={anchor=west},column sep=8pt},
  tick label style={font=\footnotesize},label style={font=\small},
  ymajorgrids,grid style={black!13},axis line style={black!65},
  every axis plot/.append style={semithick,mark size=2.2pt}]
\addplot[routePublic,mark=*] table[x=private,y=suffix]{figures/causal-sweep.dat};
\addlegendentry{Private suffix}
\addplot[routeSecure,dashed,mark=square*] table[x=private,y=prefix]{figures/causal-sweep.dat};
\addlegendentry{Private prefix}
\addplot[routeLocal,densely dotted,mark=triangle*] table[x=private,y=interleaved]{figures/causal-sweep.dat};
\addlegendentry{Random placement, measured}
\addplot[black,only marks,mark=o,mark size=3.3pt] table[x=private,y=expected]{figures/causal-sweep.dat};
\addlegendentry{Random placement, analytic mean}
\end{axis}
\end{tikzpicture}
\Description{The public-output fraction declines linearly when private tokens form a suffix and drops to zero when they form a nonempty prefix. For random placement, measurements follow the analytic mean.}
\caption{Closure-labeled public-output fraction versus private-input fraction in the CPU
diagnostic ($L=16$, 48 paired trials per point). Open circles show the exact
expectation for uniformly chosen private positions. Lines guide the eye
between tested fractions.}
\label{fig:causal-sweep}
\end{figure}
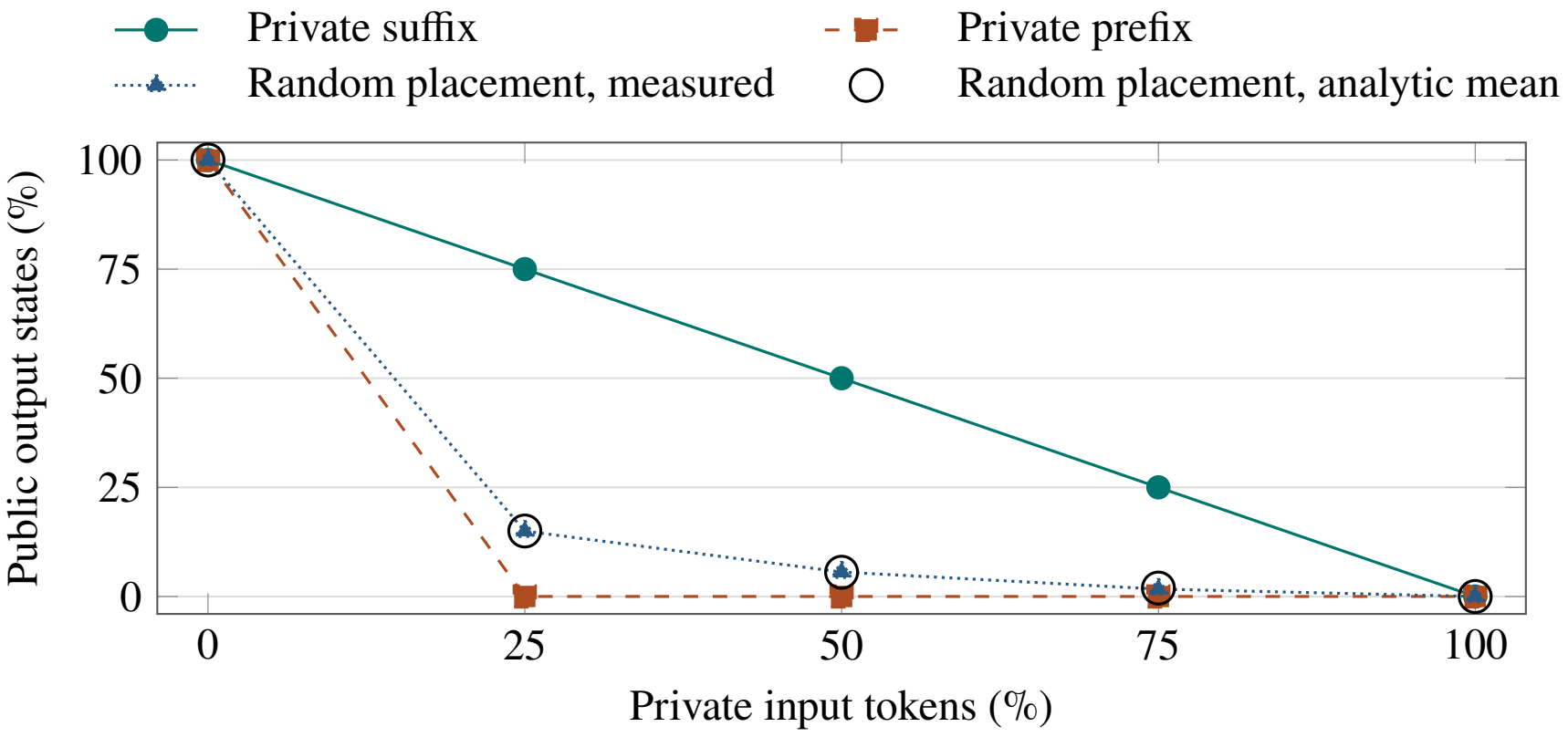

Figure~\ref{fig:causal-sweep} extends the comparison across all tested
private fractions. The public-output fraction computed from sampled dependency labels tracks the analytic expectation from Eq.~\eqref{eq:prefix} and the public-gap
argument, with a maximum absolute difference below 0.24 percentage points
over the five sampled fractions.

\paragraph{Pretrained model check.}
We use Pythia~\cite{pythia} for the same comparison. The 70M deduplicated
checkpoint runs on CPU in Transformers eager FP32. Twelve synthetic record templates each
supply two value pairs. In each pair only one token varies. Moving that field
earlier or later preserves the token inventory and gives 24 pairs per
placement. Next-token distribution total variation (TV) is zero before the
changed token. With threshold $10^{-5}$, 290/290 unchanged-token suffix
positions change for early placement and 82/82 for late placement.
Reusing the exact public prefix KV cache preserves 1,928/1,928 top-1
predictions, with maximum distribution TV $0.00110$ versus full prefill.
These are plaintext tests on one checkpoint and synthetic text. The
position counts are descriptive within prompts.

\section{Protected Operators in Pretrained Pythia}
\label{sec:protected-pythia}
\paragraph{Task contract.}
For each synthetic record in Sec.~\ref{sec:cpu}, the model scores
four candidate tokens for repeating an input field. The candidate set $C$
is fixed by the task schema and independent of the private value.
An isolated projection experiment uses both complete prefill and
public-prefix KV reuse on the 48 prompt pairs. Both Transformer bodies
run on the trusted client.

\paragraph{Projection protocol.}
For Pythia-70M the public head $W$ has 50,304 rows and hidden width 512. The client rounds
the final hidden vector $h$ to signed fixed point, using scale $2^{16}$ for
both $h$ and $W$. It uploads fresh uniform additive shares $h_0,h_1$ in
$\mathbb{Z}_{2^{64}}$. Workers independently apply the public projection.
If policy permits disclosing $C$, each worker returns only $W_C h_i$.
Otherwise it returns its full share vector and the client extracts $C$
after reconstruction. Linearity gives $W_C h_0 + W_C h_1 = W_C h$ in the
ring. The implementation checks a bound that ensures the unshared dot
products fit in signed 64 bits. No inter-worker messages or dealer
correlations are needed for this linear operator.

\paragraph{Attention-score protocol.}
For Pythia's second layer, head zero, we take post-RoPE $Q,K$ on the
client. Policy admits only positions before the earliest private token
as public. Public--public dot products are clear, mixed dot products
are linear on shares, and private--private products use fresh
dealer-assisted Beaver correlations~\cite{beaver}. For length $L$, prefix $p$ and
head width $d=64$, the causal triangle uses $dL(L+1)/2$ protected
scalar products with all operands shared and $d(L-p)(L-p+1)/2$
under selective execution. In isolated tests, 40,976 scores and 480
candidate projections match the exact ring references. Maximum QK
error against floating scores is $9.73\times10^{-5}$.

\paragraph{Composed forward and controls.}
We run five policies in randomized order on an Apple M4 with 16 GB RAM.
The client applies masking, softmax and AV to reconstructed QK scores
and later shares the final hidden state for projection. We cross QK
prefix disclosure with projection-row restriction and add a private-selector
control. All runs prefill completely over established sockets. Timings
include preprocessing, execution and reconstruction and exclude reference
checks. Payload sums cover both directions and exclude network headers and
two 8-byte QK telemetry counters.

All 480 runs match the fixed-point references and all 96 FP32 decisions.
Every policy recovers 88 gold fields. Maximum absolute candidate logit
error is below 0.01114. The client QK channel has a median of 44,320
bytes in each arm.
The private selector returns the full head without sending IDs. A
visible schema may identify the candidates. Relative to rows-only,
the median of the 96 per-prompt rows-only/Joint ratios is $5.55$
for total payload and $1.19$ for elapsed time (Table~\ref{tab:composed}). Direct local
projection outperforms both TCP projections in isolation.

\begin{table}[t]
\centering
\caption{Composed Pythia-70M forward with protected QK scores for one
attention head and protected output projection. All-shared QK shares
all QK inputs for that head. Values are medians on the same 96 prompts
per policy on TCP loopback. Payload is in bytes. Total sums the peer, dealer, QK client
and head payload for each request before taking the median. Bold marks
the lowest displayed value per metric.}
\label{tab:composed}
\small\renewcommand{\arraystretch}{1.12}\setlength{\tabcolsep}{5pt}
\begin{tabular}{@{}lrrrrrr@{}}
\toprule
Policy & QK peer & Dealer & QK client & Head & Total & Time (ms)\\
\midrule
All-shared QK / full head & 430080 & 645146 & \textbf{44320} & 813064 & 1932610 & 14.03 \\
Selective QK only & \textbf{77824} & \textbf{116762} & \textbf{44320} & 813064 & 1053258 & 13.26 \\
Head rows only & 430080 & 645146 & \textbf{44320} & \textbf{8296} & 1127842 & 5.71 \\
Joint & \textbf{77824} & \textbf{116762} & \textbf{44320} & \textbf{8296} & \textbf{248490} & \textbf{4.96} \\
Joint, private pool & \textbf{77824} & \textbf{116762} & \textbf{44320} & 813064 & 1053258 & 13.24 \\
\bottomrule

\end{tabular}
\end{table}

\section{Compiling a Task Rewrite into Protected Pythia}
\label{sec:compiled}
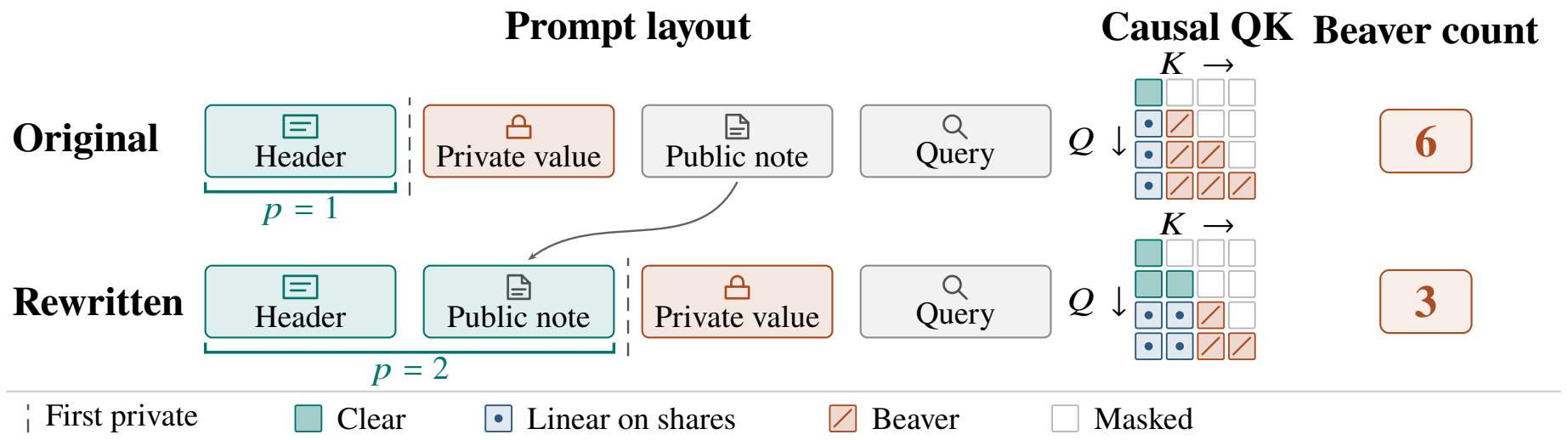
\begin{figure}[!t]
\centering
\begin{tikzpicture}[
  x=1cm,y=1cm,font=\scriptsize,
  token/.style={draw=black!45,fill=black!5,rounded corners=1.5pt,
    minimum width=1.48cm,minimum height=.56cm,inner sep=0pt},
  prefix token/.style={draw=routePublic,fill=routePublic!12},
  private token/.style={draw=routeSecure,fill=routeSecure!13},
  glyph/.style={line width=.51pt,line cap=round,line join=round},
  boundary/.style={black!67,densely dashed,line width=.45pt},
  score/.style={rounded corners=.35pt,line width=.35pt},
  clear score/.style={draw=routePublic,fill=routePublic!36},
  shared score/.style={draw=routeLocal,fill=routeLocal!14},
  beaver score/.style={draw=routeSecure,fill=routeSecure!21},
  masked score/.style={draw=black!28,fill=white}
]
\path[use as bounding box] (0,.29) rectangle (12.1,-3.09);
\node[font=\footnotesize\bfseries] at (4.84,.08) {Prompt layout};
\node[font=\footnotesize\bfseries] at (9.27,.08) {Causal QK};
\node[font=\footnotesize\bfseries] at (11.05,.08) {Beaver count};

\foreach \layout/\prefix/\y in {Original/1/-.79,Rewritten/2/-2.04} {
  \node[font=\footnotesize\bfseries,anchor=west,inner sep=0pt] at (.04,\y) {\layout};
  \node[token,prefix token] at (2.29,\y) {};
  \node[token] at (7.39,\y) {};
  \pgfmathsetmacro{\privateX}{2.29+1.70*\prefix}
  \pgfmathsetmacro{\noteX}{9.68-\privateX}
  \pgfmathsetmacro{\gateX}{\privateX-.85}
  \node[token,private token] at (\privateX,\y) {};
  \ifnum\prefix=2
    \node[token,prefix token] at (\noteX,\y) {};
  \else
    \node[token] at (\noteX,\y) {};
  \fi
  \begin{scope}[shift={(2.29,\y)}]
    \draw[glyph,routePublic] (-.13,.027) rectangle (.13,.20)
      (-.075,.14) -- (.075,.14) (-.075,.087) -- (.038,.087);
    \node[inner sep=0pt] at (0,-.117) {Header};
  \end{scope}
  \begin{scope}[shift={(\privateX,\y)}]
    \draw[glyph,routeSecure] (-.09,.116) rectangle (.09,.025)
      (-.047,.116) -- (-.047,.151) arc[start angle=180,end angle=0,radius=.047]
      -- (.047,.116);
    \node[inner sep=0pt] at (0,-.117) {Private value};
  \end{scope}
  \begin{scope}[shift={(\noteX,\y)}]
    \draw[glyph,black!68]
      (-.085,.021) -- (.085,.021) -- (.085,.143)
      -- (.024,.204) -- (-.085,.204) -- cycle
      (.024,.204) -- (.024,.143) -- (.085,.143)
      (-.051,.095) -- (.051,.095) (-.051,.057) -- (.025,.057);
    \node[inner sep=0pt] at (0,-.117) {Public note};
  \end{scope}
  \begin{scope}[shift={(7.39,\y)}]
    \draw[glyph,black!68] (-.027,.133) circle[radius=.066]
      (.020,.086) -- (.085,.022);
    \node[inner sep=0pt] at (0,-.117) {Query};
  \end{scope}
  \draw[boundary] (\gateX,{\y-.425}) -- (\gateX,{\y+.34});
  \draw[routePublic,line width=.65pt] (1.55,{\y-.32}) -- ++(0,-.075)
    -- ({\gateX-.11},{\y-.395}) -- ++(0,.075);
  \node[text=routePublic,anchor=north,inner sep=.35pt]
    at ({(1.55+\gateX-.11)/2},{\y-.41}) {$p=\prefix$};

  \begin{scope}[shift={(8.79,{\y+.48})}]
    \node[inner sep=0pt,anchor=south] at (.48,.035) {$K\,\rightarrow$};
    \node[inner sep=0pt,anchor=east] at (-.055,-.48) {$Q\,\downarrow$};
    \foreach \row in {1,...,4} {
      \foreach \col in {1,...,4} {
        \begin{scope}[shift={({.242*(\col-1)},{-.242*(\row-1)})}]
          \ifnum\col>\row
            \draw[score,masked score] (0,0) rectangle (.204,-.204);
          \else\ifnum\row>\prefix
            \ifnum\col>\prefix
              \draw[score,beaver score] (0,0) rectangle (.204,-.204);
              \draw[routeSecure,line width=.43pt] (.031,-.17) -- (.17,-.031);
            \else
              \draw[score,shared score] (0,0) rectangle (.204,-.204);
              \fill[routeLocal] (.102,-.102) circle[radius=.032];
            \fi
          \else
            \draw[score,clear score] (0,0) rectangle (.204,-.204);
          \fi\fi
        \end{scope}
      }
    }
  \end{scope}
  \pgfmathtruncatemacro{\beaverCount}{(4-\prefix)*(5-\prefix)/2}
  \node[draw=routeSecure,fill=routeSecure!9,rounded corners=2pt,
    minimum width=.71cm,minimum height=.49cm,text=routeSecure,
    font=\normalsize\bfseries] at (11.05,\y) {\beaverCount};
}

\draw[-{Stealth[length=2pt]},black!62,line width=.45pt]
  (5.69,-1.108) to[out=-117,in=37] (4.06,-1.718);
\begin{scope}[shift={(0,-2.95)}]
  \draw[black!18,line width=.45pt] (0,.21) -- (12.1,.21);
  \draw[boundary] (.17,-.11) -- (.17,.11);
  \node[anchor=west,inner sep=0pt] at (.30,0) {First private};
  \draw[score,clear score] (2.25,.102) rectangle ++(.204,-.204);
  \node[anchor=west,inner sep=0pt] at (2.57,0) {Clear};
  \draw[score,shared score] (3.73,.102) rectangle ++(.204,-.204);
  \fill[routeLocal] (3.832,0) circle[radius=.032];
  \node[anchor=west,inner sep=0pt] at (4.05,0) {Linear on shares};
  \draw[score,beaver score] (6.41,.102) rectangle ++(.204,-.204);
  \draw[routeSecure,line width=.43pt] (6.441,-.068) -- (6.58,.071);
  \node[anchor=west,inner sep=0pt] at (6.73,0) {Beaver};
  \draw[score,masked score] (8.14,.102) rectangle ++(.204,-.204);
  \node[anchor=west,inner sep=0pt] at (8.46,0) {Masked};
\end{scope}
\end{tikzpicture}
\Description{The rewritten prompt moves the same public note before the private value. The approved prefix grows from one position to two. The causal QK grids show fewer orange private-private dot products, while blue scores with one public operand are linear on shares.}
\caption{Public-note lift for an order-insensitive record. In this
four-position schematic, moving the note extends the approved prefix
and reduces the number of causal QK cells requiring Beaver multiplication
from six to three. Each such cell takes $d$ scalar products for a
$d$-dimensional head.}
\label{fig:record-lift}
\end{figure}

\paragraph{Typed rewrite.}
In a disjoint set of 12 synthetic record templates, each schema declares a
private field, an authorized public note and four authorized candidate
tokens. The task repeats the private field. For an order-insensitive
schema the compiler can lift the public note ahead of the field, keeping
the record values and final query fixed (Fig.~\ref{fig:record-lift}).
It tokenizes both layouts for each allowed binding and verifies identical
token multisets, identical shapes, and a stable private-token offset and
prefix within each layout. These checks rule out padding effects and
make layout choice independent of the actual secret. The admission
rule rejects the lift when the note is private or the record's
schema is order-sensitive. We exercise both rejection cases on all
12 schemas. Record equivalence preserves the task label, while
model predictions depend on the resulting serialization.

\paragraph{Controls.}
The restricted planner evaluates the two legal layouts and minimizes
the private QK product count from Sec.~\ref{sec:protected-pythia}.
With the same sequence length and output rows this also minimizes
total application bytes. We cross the original and rewritten layouts
with all-shared and selective QK. An independently written
public-first serializer with selective QK supplies a manual
control. All five policies return the same four authorized rows under
the same 2PC protocol. On Pythia-70M, four bindings per schema give 48 matched
requests and 240 measured TCP executions in randomized policy order.
Timings cover protected request execution on established sockets.
Median cold planning time for considering both layouts is 0.38 ms per
schema and is reported separately.

\begin{table}[!ht]
\centering
\caption{Task layout and protected attention on 48 matched TCP requests
per policy. Authorized output rows are fixed. Disclosed prefix length and
application payload are means. Elapsed time is a request median.
Total bytes include peer, client, dealer and head traffic. Bold marks the
lowest cost and highest correctness per column.}
\label{tab:compiled}
\small\renewcommand{\arraystretch}{1.12}\setlength{\tabcolsep}{5pt}
\begin{tabular}{@{}lrrrrr@{}}
\toprule
Policy & Prefix & QK peer (kB) & Total (kB) & Time (ms) & Correct\\
\midrule
Original, all shared & 0.00 & 503.0 & 1,313.8 & 6.15 & 47/48 \\
Original, selective & 7.92 & 206.8 & 573.6 & 5.35 & 47/48 \\
Rewrite, all shared & 0.00 & 503.0 & 1,313.8 & 6.22 & \textbf{48/48} \\
Automatic + selective & 17.08 & \textbf{25.6} & \textbf{120.5} & \textbf{4.87} & \textbf{48/48} \\
Manual + selective & 17.08 & \textbf{25.6} & \textbf{120.5} & \textbf{4.87} & \textbf{48/48} \\
\bottomrule

\end{tabular}
\end{table}

\paragraph{Results.}
With selective QK, the lift increases the mean disclosed prefix from
7.92 to 17.08 tokens at an unchanged mean length of 21.58.
Relative to operator selection on the original layout, mean peer
openings fall by 87.6\% and the median paired total payload ratio is
4.67. The corresponding measured latency ratio is 1.10. The
rewrite-only and original all-shared arms have identical traffic.
The manual control and automatic planner choose identical token
sequences and attain identical payload and fixed-point scores.
These controls link the reduction to the larger prefix and selective
QK placement (Table~\ref{tab:compiled}).

All protected QK and projection outputs match their fixed-point
references. All decisions agree with FP32 within the same layout.
Reordering changes the logits in every case. The original layout
correctly repeats 47 fields and the rewritten layout 48, with one
wrong-to-correct transition on Pythia-70M.

\subsection{Public Context Length and Trusted-Local Baselines}
\label{sec:scale}
We append zero, three or nine sentences to each public note and repeat
the five policies on the 70M and 160M deduplicated Pythia checkpoints.
Both have identical tokenized prompts, authorized prefixes and 64-wide
QK heads. Local FP32 uses the same tokens and four candidate rows as its
protected counterpart. A parser reads the field directly from the record.
For each model and tier, 48 requests per arm with randomized arm order
give $48\times9\times3\times2=2{,}592$ executions. Timings exclude loading,
compilation, tokenization and reference checks and include dealer work
for protected arms.

\begin{table}[!ht]
\centering
\caption{Public-note length sweep on TCP loopback. Op. is operator
selection on the original layout. Joint adds the rewrite. Mean total
payload covers QK peer, dealer, client and head channels. Local is native
FP32 on the Joint layout and sends zero bytes. Bold marks the lowest
payload and latency and highest correctness within each row.}
\label{tab:scale}
\small\renewcommand{\arraystretch}{1.1}\setlength{\tabcolsep}{4pt}
\begin{tabular}{@{}llrrrrrrr@{}}
\toprule
& & \multicolumn{2}{c}{Payload (MB)} & \multicolumn{3}{c}{Median time (ms)} &
\multicolumn{2}{c}{Correct (of 48)}\\
\cmidrule(lr){3-4}\cmidrule(lr){5-7}\cmidrule(l){8-9}
Model & Tokens & Op. & Joint & Op. & Joint & Local & Op. & Joint\\
\midrule
70M & 19--25 & 0.574 & \textbf{0.120} & 5.51 & 4.95 & \textbf{3.99} & 47 & \textbf{48} \\
 & 46--52 & 4.469 & \textbf{0.191} & 11.36 & 6.40 & \textbf{5.24} & \textbf{48} & \textbf{48} \\
 & 105--111 & 26.011 & \textbf{0.386} & 42.12 & 10.59 & \textbf{8.90} & \textbf{48} & \textbf{48} \\
\addlinespace
160M & 19--25 & 0.578 & \textbf{0.125} & 15.79 & 15.16 & \textbf{14.14} & \textbf{39} & 27 \\
 & 46--52 & 4.473 & \textbf{0.195} & 25.28 & 20.42 & \textbf{19.08} & \textbf{39} & 26 \\
 & 105--111 & 26.015 & \textbf{0.390} & 62.53 & 31.97 & \textbf{31.01} & \textbf{35} & 24 \\
\bottomrule

\end{tabular}
\end{table}

Moving public text before the private field fixes the private suffix
length per schema. Mean Joint openings stay at 25,600 bytes for both
checkpoints. The 768-wide output head adds 4,096 bytes per 160M request
relative to 70M. Joint total traffic still grows because the client sends
full-length Q/K and receives the causal triangle, accounting for
$2048L+8L(L+1)$ client-channel bytes. Local FP32 has the lowest median
among model routes at all tiers
(Table~\ref{tab:scale}). The local parser solves all 288 serialized
inputs per sweep in about 4 microseconds per prepared input.

\paragraph{Task quality.}
All 1,440 protected decisions match their own layout's FP32 decision.
Across the three tiers on 160M, moving the note changes 40 correct
predictions to wrong and four wrong predictions to correct. Accuracy
falls from 113/144 to 77/144. The three tiers reuse semantic records, so
these counts describe the paired samples without assuming independence.

\paragraph{Finite-domain layout agreement.}
The gate compiles both layouts and runs eight native FP32 forwards
over four values in the public candidate domain. The selected binding
remains private. The gate stores a decision for the fixed checkpoint,
schema and length tier. It admits the rewrite if both layouts agree
on all four choices and the rewrite reduces private QK products.
Otherwise it retains the original layout with selective QK. We time
216 such checks and run 576 protected forwards on the same bindings in
randomized pair order. We verify the fixed-point route independently
against its FP32 choice. Warm times include tensor preparation and
protected execution and exclude loading, socket setup and ring checks.

All 288 protected pairs agree with the original choices, including
baseline errors. We rerun the protected operators to measure their
cost. The finite domain also permits a trusted local lookup of the
cached choices. On 160M the gate admits 12 of 36 schema--tier combinations.
Median paired byte savings are zero at each tier, while aggregate
traffic falls by 30\%, 40\% and 16\%. At the longest tier only two
schemas pass and the median warm time ratio is 1.002,
which shows little latency change on loopback
(Table~\ref{tab:gate}). Two of five admitted 160M schemas at the shortest
tier show no positive mean warm savings. These checks cover the same
enumerated domain used for admission.

\begin{table}[!ht]
\centering
\caption{Finite-domain layout gate on TCP loopback. Positive counts
admitted schemas with positive mean warm savings. Setup is the median
of per-schema median checks. The warm ratio compares paired
operator-only and gated time over all 48 requests. Break-even is the
projected median request count over positive schemas only, relative to
operator-only execution, using each schema's setup and warm savings.
Bold marks per-model extrema across the displayed length tiers.}
\label{tab:gate}
\small\renewcommand{\arraystretch}{1.08}\setlength{\tabcolsep}{4pt}
\begin{tabular}{@{}llrrrrr@{}}
\toprule
Model & Tokens & Admitted & Positive & Setup (ms) & Warm ratio & Break-even\\
\midrule
70M & 19--25 & 11/12 & 11 & \textbf{31.89} & 1.093 & 56 \\
 & 46--52 & \textbf{12/12} & \textbf{12} & 40.52 & 1.788 & 9 \\
 & 105--111 & \textbf{12/12} & \textbf{12} & 69.78 & \textbf{4.155} & \textbf{3} \\
\addlinespace
160M & 19--25 & \textbf{5/12} & 3 & \textbf{111.45} & 1.002 & 229 \\
 & 46--52 & \textbf{5/12} & \textbf{5} & 150.95 & \textbf{1.057} & 30 \\
 & 105--111 & 2/12 & 2 & 253.37 & 1.002 & \textbf{9} \\
\bottomrule

\end{tabular}
\end{table}

\paragraph{SST-2 layout sensitivity.}
We use all 872 official GLUE SST-2 development examples~\cite{sst,glue},
with 428 negative and 444 positive labels. A fixed zero-shot prompt pair
scores two single-token labels with the review treated as private.
Moving a public instruction grows the approved Pythia prefix from 18 to
33 tokens. Paired lengths (39--96 tokens), token multisets and private
spans match. The 160M accuracy change reverses the field-copy result.
On 70M accuracy stays near the 444/872 majority baseline as correct
positive predictions fall from 58 to 31 (Table~\ref{tab:sst2}).
All 3,488 protected forwards match their fixed-point references.
Quantization changes two 70M choices with absolute FP32 label margins
below $5\times10^{-4}$. Mean QK peer openings fall from 1.994 to
0.909 MB in both models.

Qwen3-0.6B~\cite{qwen3} uses the same literal prompts in CPU FP32
without a chat wrapper. Its approved prefix grows from 17 to 31 tokens.
After rewriting, only 16 predictions are positive. Accuracy equals the
majority baseline, with 3.6\% positive recall. Table~\ref{tab:sst2} reports
recall for each class. The observed changes apply to this fixed prompt
pair and development split. The reviews fall outside the enumerated
gate domain. We did not check overlap with training data.

\begin{table}[!ht]
\centering
\caption{Paired native FP32 choices on all 872 SST-2 development
examples. Recall columns show original $\to$ rewritten percentages.
Change is the accuracy difference in percentage points with descriptive
95\% paired-bootstrap intervals. Bold marks the higher accuracy and
class recall across layouts for each model. Qwen3 was evaluated in plaintext.}
\label{tab:sst2}
\small\renewcommand{\arraystretch}{1.12}\setlength{\tabcolsep}{5pt}
\begin{tabular}{@{}lrrrrr@{}}
\toprule
Model & Original & Rewrite & Neg. recall & Pos. recall & Change (pp)\\
\midrule
Pythia-70M & 441/872 & \textbf{452/872} & $89.5\to \mathbf{98.4}$ & $\mathbf{13.1}\to 7.0$ & $+1.3\,[-0.8,\,3.3]$ \\
Pythia-160M & 549/872 & \textbf{649/872} & $36.4\to \mathbf{59.3}$ & $88.5\to \mathbf{89.0}$ & $+11.5\,[8.7,\,14.3]$ \\
Qwen3-0.6B & 439/872 & \textbf{444/872} & $99.8\to \mathbf{100.0}$ & $2.7\to \mathbf{3.6}$ & $+0.6\,[-0.6,\,1.7]$ \\
\bottomrule

\end{tabular}
\end{table}

\section{Related Work}
Prior work studies encrypted retrieval, cloud--edge routing, local
sanitization, intent-based private routing and locally perturbed
embeddings~\cite{ppmi,prism,minim,agenticppml,splitdenoise}. Agent runtimes
reuse plans, remote code and KV state~\cite{runtime-stack,apc,collab,relaycache}.
Serving studies examine KV capacity under bursty demand and tiered
placement under lookup deadlines~\cite{huang-bursts,huang-lookup}.
General graph planning, scheduling and information-flow control
provide context for extending this layout rule~\cite{compiler,egg,heft,sabelfeld,cocoon}.

Song et al.~\cite{promptseparation} use a modified attention mask and
KV precomputation to separate public and private prompt tokens. We
keep the native causal mask fixed and move an authorized input span.
In short-video moderation, IPS uses supervised auxiliary questions
during fine-tuning~\cite{ips}. PrefixLift changes prompt order at
inference time with the checkpoint and task fixed.
Marill changes the model through fine-tuning to reduce MPC work,
whereas MPCache selects and evicts KV entries during decoding
~\cite{marill,mpcache}. Our experiment varies prompt order at prefill
on a fixed checkpoint, making it possible to attribute changes in
communication and predictions to the tested layouts. Prior work on
secure inference offers alternative protocol designs and execution
backends~\cite{bolt,puma,secretflow,mpspdz,soal,fusefss,blb}.

\section{Limitations, Ethics, and Conclusion}
The protected experiments cover two checkpoints in one family and
sequential loopback runs. Trusted-local FP32 has lower median latency
at each tested length. A parser also solves the synthetic field-copy task, making that
task a diagnostic for communication and prediction changes. The
exhaustive gate preserves decisions only over the enumerated bindings
for a fixed checkpoint, including its original errors. The SST-2
experiment examines layout sensitivity on inputs beyond that finite
domain using one prompt pair. Generation, multiple protected layers
and deployment over independent hosts remain to be evaluated.

\paragraph{Code and data availability.}
Scripts, checkpoint identifiers, per-request archives and verification
commands are available at
\href{https://github.com/YuSun798/blocksys}{github.com/YuSun798/blocksys}.

\begin{credits}
\subsubsection{\ackname} OpenAI Codex assisted with consolidating and
editing the manuscript and preparing experiment code. Gemini Nano Banana
rendered visual references for the TikZ schematics in
Figs.~\ref{fig:arch} and~\ref{fig:record-lift}.
Measurements come from executable evaluations and archived records.
\subsubsection{\discintname} The authors declare no competing interests relevant to this work.
\end{credits}

\end{document}